\documentclass[11pt]{article}

\usepackage[T1]{fontenc}
\usepackage[scaled]{helvet}

\usepackage{graphicx}
\usepackage{float}
\usepackage[version=3]{mhchem}
\usepackage{amsmath,amsfonts,amssymb}
\usepackage{mathptmx}

\usepackage{authblk}
\usepackage[super,sort&compress]{natbib}
\usepackage[resetlabels,labeled]{multibib}
\newcites{supp}{References}
\bibliographystylesupp{naturemag}

\usepackage[
  left=26mm,
  right=26mm,
  top=15mm,
  bottom=15mm,
  headheight=12pt,
  letterpaper
]{geometry}

\usepackage[
  labelfont={bf,sf},
  labelsep=period,
  justification=raggedright
]{caption}

\usepackage[colorlinks=true,allcolors=blue]{hyperref}
\usepackage{etoolbox}

\makeatletter
\patchcmd{\@maketitle}{\begin{center}}{\begin{flushleft}}{}{}
\patchcmd{\@maketitle}{\end{center}}{\end{flushleft}}{}{}
\patchcmd{\@maketitle}{\LARGE \@title}{\LARGE\bfseries \@title}{}{}
\renewcommand\maketitle{%
  {%
   \AB@maketitle}%
}
\makeatother

\title{Life as an anomaly against a systemic baseline}
\author[1]{Tereza Constantinou}
\affil[1]{Institute of Astronomy, University of Cambridge, Cambridge, CB3 0HA, UK}
\date{}

\begin{document}
\maketitle



\noindent \textbf{On exoplanets, life is recognisable as a deviation from abiotic expectation. Yet, that expectation is set by latent variables, historical or stochastic, that cannot be recovered from a spectrum alone. Observations of obligate uninhabited neighbours can help constrain these otherwise inaccessible variables; having shared a natal disc, a stellar irradiation history, and a linked dynamical evolution with the target world. Systemic retrievals use these biologically-uncomplicated worlds to marginalise over shared latent parameters, and define a system-specific abiotic baseline. It is against this baseline that potentially biological anomalies canbe identified. }
\\
\\

In the study of the physical universe, we rely on the assumption that the laws of nature are universal, allowing us to build a coherent understanding of planets, stars, and galaxies from a distance. The study of life, however, occupies a more precarious position. Life's origins and prevalence in the universe are controlled by processes we do not yet fully understand, nor do we know if it is an inevitable consequence of physics and chemistry. Unlike planets, stars, and galaxies, life offers us only a single confirmed example. With a sample size of one, and with much of its earliest history obscured, we cannot yet build a general theory of life’s emergence or distribution in the universe. We are therefore unable to distinguish which features of Earth’s biosphere are universal requirements and which are contingent outcomes of chance events along our planet’s particular evolutionary path.

Yet Earth remains our only guide. It provides the sole empirical record of how a living planet appears when viewed from afar, and therefore the only template for identifying life beyond the Solar System. The search for life elsewhere is centred on signals produced by life on Earth. These signals, broadly termed biosignatures, encompass a wide range of potential observables, from atmospheric chemistry to surface reflectance and temporal variability (ref.~\citenum{schwieterman2018exoplanet}, and references therein). For exoplanets, atmospheric chemistry is the most accessible of these.

Atmospheric characterisation of exoplanets has entered a regime in which candidate biosignature gases like methane can be detected\cite{madhusudhan2023carbon}. Yet detection alone does not settle attribution. Some gases, or combinations of gases, are currently known only from biology, or are far more plausibly explained by it. But even then, the claim requires testable attribution: whether abiotic chemistry, geology and photochemistry can be ruled out for the planet in question, and whether biology can be ruled in. 

Because we do not know which features of the biosphere are Earth-specific contingencies, a challenge lies even in defining what atmospheric signatures would count as evidence for life. We cannot assume that life elsewhere will use the same metabolisms or environmental pathways as life on Earth\cite{bruylants2010useful}. What is more universal instead is a tentative criterion: life as whatever abiotic chemistry, physics, and geology cannot explain\cite{cleland2019moving}. A biosignature is, in this sense, a potentially biological anomaly\cite{cleland2019moving} measured against a defined abiotic baseline of the planet in question\cite{mcmahon2024astrobiology, constantinou2025comparative}.

For an individual planet, the abiotic baseline is difficult to recover, because the relevant abiotic parameter space is high-dimensional, and largely latent. The problem is not simply one of measurement, but of missing context. Ref.~\citenum{constantinou2025comparative} argues that the abiotic baseline is best calibrated not planet by planet, but at the system level.

\subsection*{Systems marginalise what planets cannot}

A retrieved spectrum gives atmospheric state at the time of observation, but not the full causal history that produced it. That history is written by processes that are both stochastic and historically contingent: volatile abundances in the natal disc, the star’s evolution, volatile delivery and escape, impact processing, and dynamical perturbation over geological time. These processes shape atmospheric composition, yet many of the controlling variables remain latent when observing a snapshot of an atmospheric spectrum. 

Because planets in the same system share formation, irradiation, and dynamical history, their atmospheres constrain a common abiotic context. Joint planetary-evolution retrievals across multiple planets in the same system, ``systemic retrievals", use this shared structure to marginalise over shared latent parameters and thus define a local abiotic baseline \cite{constantinou2025comparative}.

\begin{figure}[!ht]
\centering
\includegraphics[width=\columnwidth]{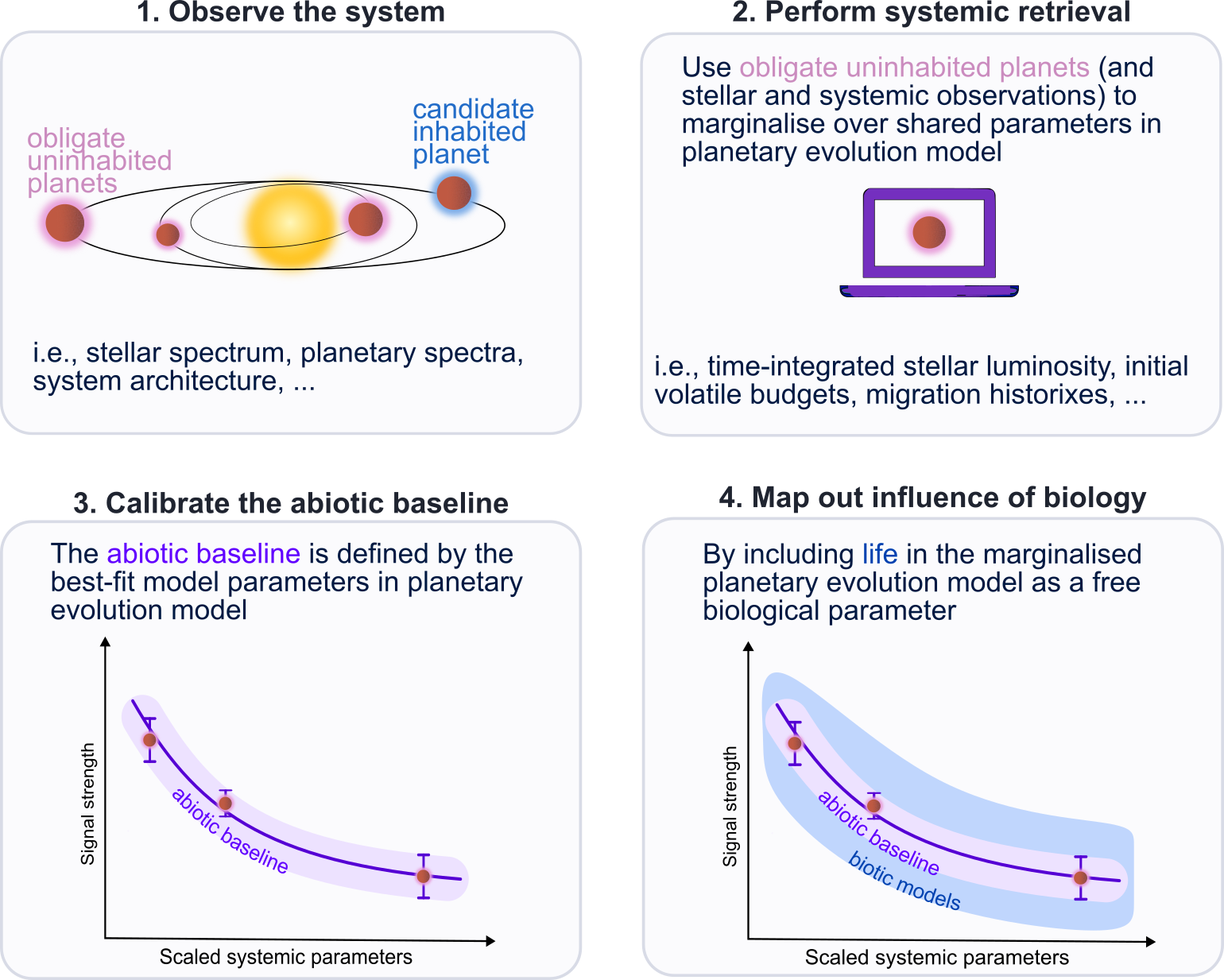}
\caption{\textbf{Construction of the abiotic baseline.} Multiple planets in the same system are characterised alongside observable properties of the star and system. A systemic retrieval then jointly models the obligate uninhabited worlds within that system, marginalising over shared latent abiotic parameters set by their common formation, irradiation history and dynamical evolution. This defines a system-specific abiotic baseline: the range of planetary states expected to arise without biology and in agreement with the observations. Biology can then be introduced as an additional component of the model to test whether any remaining anomaly in a habitable-zone candidate is better explained biologically than abiotically.}
\label{fig:steps}
\end{figure}

The resulting abiotic baseline is the range of atmospheric states expected for a lifeless planet once the shared history of its system has been taken into account (Fig.~\ref{fig:steps}). In this way, the baseline offers a reference frame to ask whether a planet looks anomalous relative to the lifeless outcomes its own system permits. Figure \ref{fig:steps} schematically illustrates how such a baseline is constructed.

Planetary systems provide the most tightly controlled version of the comparison, but the same logic can also be extended beyond individual systems to broader planetary populations. A sub-Neptune, for example, may appear anomalous not only relative to its neighbours, but relative to the wider sub-Neptune population. For such cross-system baselines, models must additionally marginalise over variation introduced by differing host stars, stellar variability, formation pathways, system architectures and long-term dynamical histories, likely introducing larger uncertainties. Nevertheless, planetary type baselines remain informative.

Ultimately, uninhabited planets are a crucial prerequisite to understanding candidate inhabited planets. They provide the control set from which the abiotic baseline (specific to the system's or planetary type's evolution) is built. The next question is how that control set is defined in practice, and how confidently such a baseline can be trusted.

\subsection*{Building the abiotic baseline}
The first step is to identify planets that can serve as obligate uninhabited controls. These could be worlds whose irradiation, bulk properties or evolutionary state make biological modification unlikely. For example, strongly irradiated inner planets or atmospheres already inconsistent with clement surface conditions. But such planets are not included in the baseline by assumption of uninhabitability alone. A planet earns its place only once its observed state is shown to be well predicted by the shared abiotic model, rather than anomalous within it. 

This is tested by leave-one-out cross-validation\cite{constantinou2025comparative}, a measure of out-of-sample predictive accuracy. Each candidate control planet is held out in turn, predicted from the abiotic model fitted to the system's remaining planets, and its out-of-sample predictive accuracy is compared against its observed state. A high out-of-sample predictive accuracy confirms that the planet's state is consistent with the system's shared abiotic history, and it is retained in the control set used to calibrate the baseline. A low out-of-sample predictive accuracy instead flags the planet as an outlier relative to its neighbours, a signal that it should be investigated further before being used to calibrate the baseline against which the candidate habitable planet is tested.

Building a baseline requires us to solve the inverse problem of planetary evolution: inferring a planet's history from its present state. Central to this is a comprehensive forward model, one that treats an atmosphere as the present state of a time-evolving system, linked to interior evolution, volatile cycling, stellar forcing, and dynamical history. Constituent parts of such a model already exist. But, for use in systemic retrievals, these components linking planet's formation and evolution must be coupled fully and made fast enough for inference (for example through emulators, GPU implementations, or other AI-assisted surrogates).

For this planet evolution model effort, Solar System planets and moons provide the natural proving ground. Here, the abundance of data across spatial and temporal scales allows these models to be stress-tested far more rigorously than is possible for exoplanets. Any failure to reproduce the observed properties of other Solar System worlds isolates a specific gap in the theoretical framework, revealing precisely where the parametrisation of a physical or chemical process remains incomplete. 

This is precisely why the framework does not require ``complete" models before it becomes useful. It is designed to work with evolving, imperfect models, since its diagnostic power lies precisely in identifying where those models fail. When observations cannot be reconciled with the best-fit abiotic model, the discrepancy isolates a clear target for refinement: where physical or chemical understanding remains incomplete, or where the inclusion of biology may be necessary.

\subsection*{Finding potentially biological anomalies}
\begin{figure}[!ht]
\centering
\includegraphics[width=\columnwidth]{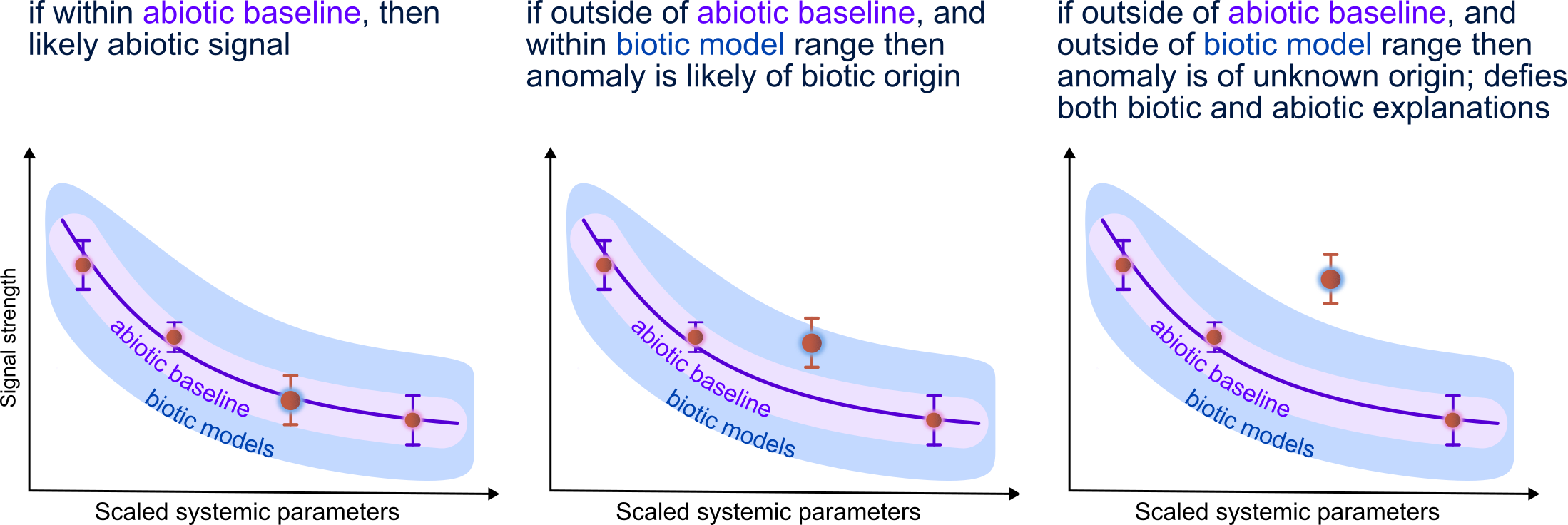}
\caption{\textbf{Comparative outcomes in life detection.} A planetary signal becomes informative only relative to an abiotic baseline. Signals consistent with that baseline are not, on present evidence, biologically informative. Signals that depart from the abiotic baseline but are reproduced by models that include biology become candidate comparative biosignatures. Signals unexplained by either abiotic or biotic models remain unresolved anomalies, motivating further work on both the abiotic baseline and the space of possible biologies.}
\label{fig:explain}
\end{figure}

Once a system-specific abiotic baseline has been established, the candidate habitable planet can be tested against it. Three outcomes can then follow, demonstrated in Fig.~\ref{fig:explain}. If the planet is well aligned with the abiotic baseline, where the locally-informed abiotic planet evolution models demonstrate high out-of-sample predictive accuracy for the observable data, it is likely to have been shaped by abiotic processes alone. If the planet is not well aligned, and has low out-of-sample predictive accuracy, the planet becomes a potentially biological anomaly. That anomaly becomes a potentially biological anomaly, with two possible interpretations.

If the anomaly can be reproduced by extending the calibrated abiotic model to include life, varying over stoichiometrically allowed biomass and metabolic diversity, it becomes a comparative biosignature. If neither the abiotic nor the biotic model predicts the observation well, the signal remains an \emph{unknown unknown}, evidence either that the abiotic baseline is still poorly calibrated, or that the biology being considered is too narrow. In that sense, the framework is designed not only to reduce false positives, but also to expose and progressively investigate false negatives\cite{ten2026false}.

\subsection*{Encoding this in mission design}

For current and near-future facilities like the James Webb Space Telescope (JWST) and the Extremely Large Telescope (ELT), time should be allocated not only to habitable-zone candidates but to the surrounding uninhabited planets within the same systems. These worlds serve as the control set required to calibrate the local abiotic baseline. The Ariel mission \citep{tinetti2018chemical} is uniquely positioned to support this framework, as its core scientific objective is the characterisation of large planetary populations to understand the chemical diversity of atmospheres at a systemic level.

For future flagship concepts such as the Habitable Worlds Observatory (HWO) \cite{tuchow2025hwo} and the Large Interferometer for Exoplanets (LIFE) \cite{quanz2022large}, the implication is architectural: mission design should be systems-first. A mission that characterises one planet per system cannot robustly attribute a detection, as it lacks the statistical power to inform the planet's abiotic expectation. Target selection criteria should therefore prioritise systems in which obligate uninhabited planets are characterisable alongside the habitable-zone candidate; yield metrics should account for the comparative inferential power that systemic retrievals provide, not only the sensitivity achieved on the primary target. These constraints must be encoded at the design stage, before architectures harden and target lists close.

The prime criterion for a life-search target is therefore not the habitability of the candidate planet alone. It is whether the system contains obligate uninhabited planets that can be characterised. This requirement is strongest in architecturally uniform systems, ``peas-in-a-pod''\citep{weiss2022architectures}, where inter-planet similarity tightens baseline calibration and sharpens the comparative biosignature test. 

This paradigm shift is now within reach. For current observing proposals, it changes how observing time is justified and allocated. For future life-finding missions, it sets what architectures must be able to do. In both cases, the same principle holds: to detect life, we must first characterise lifelessness in the same system. 

\bibliography{references}

\end{document}